\documentclass[article,twocolumn,superscriptaddress,nofootinbib,floatfix]{revtex4}

\usepackage{amsmath, latexsym, amssymb, hyperref, graphicx, color, multirow, makecell, diagbox}
\usepackage{tabularx}
\usepackage[T1]{fontenc}

\usepackage{dcolumn}
\usepackage{bm}
\usepackage{xspace}

\usepackage{float}
\usepackage{epsfig}
\usepackage{longtable}
\usepackage{rotating}
\usepackage{ulem}
\usepackage{amssymb}
\usepackage{amsmath}
\usepackage{txfonts}
\usepackage{upgreek}
\usepackage{mathtools}
\usepackage{tabularx}
\usepackage{booktabs}

\usepackage{soul} 

\usepackage{graphicx}
\usepackage{amsmath}
\usepackage{dcolumn}
\usepackage{bm}
\usepackage{epsfig}
\usepackage{color}
\usepackage{longtable}
\usepackage{amsmath}
\usepackage{amssymb}
\usepackage{natbib} 
\usepackage[utf8]{inputenc}
\usepackage{braket}
\usepackage{tikz}
\usepackage{makecell}
\usepackage[flushleft]{threeparttable}
\usepackage[utf8]{inputenc}
\usepackage{multirow}
\usepackage{isotope}
\usepackage{array}
\usepackage{siunitx}

\usepackage[capitalize]{cleveref}
\definecolor{nicered}{rgb}{.7,.1,.1}
\definecolor{nicegreen}{rgb}{.1,.5,.1}
\definecolor{darkblue}{rgb}{0,0,.5}
\hypersetup{colorlinks, citecolor=nicegreen,linkcolor=nicered, urlcolor=darkblue}
\usepackage{multirow}
\usepackage{slashed}
\usepackage{verbatim}

\def\ttt#1{\texttt{\small #1}}

\newcommand{\gagaga}{\gamma\gamma\gamma}

\newcommand{\sqrts}{\sqrt{s}}
\newcommand{\sqrtsNN}{\!\sqrt{s_\mathrm{NN}}}

\newcommand{\Eg}{E^{\gamma}}
\newcommand{\ETg}{E^{\gamma}_\text{T}}
\newcommand{\etag}{\eta^{\gamma}}

\newcommand{\LumiInt}{\mathcal{L}_{\mathrm{\tiny{int}}}}

\newcommand{\gammaUPC}{\ttt{gamma-UPC}}

\usepackage{xspace}
\newcommand*{\elm}{e.m.}

\newcommand*{\cm}{c.m.\@\xspace}

\begin{document}

\title{Observing Delbrück Scattering via monophoton production at hadron colliders}

\author{Jonas Sommerfeldt}\email{jonas.sommerfeldt@lkb.upmc.fr}
\affiliation{Laboratoire Kastler Brossel, Sorbonne Universit\'e, CNRS, ENS-PSL Research University, Coll\`ege de France, F-75005 Paris, France}
\author{David~d'Enterria}\email{david.denterria@cern.ch}
\affiliation{CERN, EP Department, CH-1211 Geneva, Switzerland}

\begin{abstract}
The production of single-photon events via Delbrück scattering (DS) in ultraperipheral collisions (UPCs) at heavy-ion colliders is investigated. Closely related to light-by-light scattering, DS proceeds at leading order through three-photon fusion, $\gagaga\to\gamma$, whereby a photon emitted by one of the colliding beams scatters off the Coulomb field of the opposing heavy-ion. Owing to its strong dependence on the nuclear charge, scaling as $Z^6$ in nucleus-nucleus (A-A) and $Z^4$ in proton-nucleus and electron-nucleus (p-A and e-A) UPCs, DS exhibits very large cross sections, peaked at forward rapidities. The total inclusive DS cross sections reach 61~b, 5.9~mb, and 3.8~mb in Pb-Pb, p-Pb, and e-Au UPCs at LHC and EIC energies, respectively. The prospects for observing this process, using zero-degree calorimeters as well as the LHCb, ALICE FoCal, and ePIC detectors, are discussed. The expected fiducial DS monophoton yields are very large, in particular, in the p-Pb and e-Au systems.
\end{abstract}

\date{\today}

\maketitle

\begin{figure}[htpb!]
\centering
\includegraphics[width=0.99\linewidth]{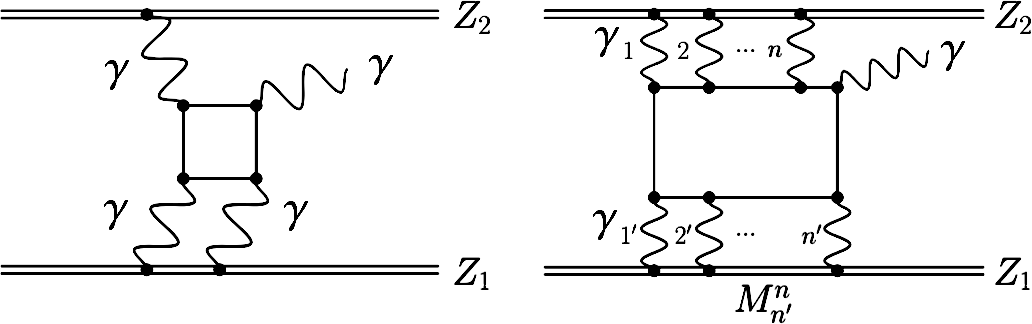}
\caption{Feynman diagrams for leading-order (left) and all-order (right) monophoton production via Delbrück scattering in the interaction of two charges $Z_1$ and $Z_2$. In the right diagram, $n$ ($n'$) photons are emitted by the projectile (target) nucleus, with amplitude $M^n_{n'}$.
\label{Fig:Feynman}}
\end{figure}

\hspace{-0.35cm}\textit{Introduction---}
Delbrück scattering (DS), the elastic scattering of photons in the Coulomb field of a nucleus via virtual charged-particle loops (Fig.~\ref{Fig:Feynman}), was first predicted in the 1930s~\cite{Meitner:1933kww,Delbruck:1933pla}, and represents one of the earliest manifestations of vacuum polarization in strong external fields. The DS cross section scales with the fourth power of the target ion charge $Z^4$, making heavy nuclei particularly efficient sources of this process. Experimentally, Delbrück scattering has been studied so far only in fixed-target experiments using MeV-GeV real photons interacting with stationary high-$Z$ materials~\cite{Jarlskog:1973aui, Baumann:1992zz, Akhmadaliev:1998zz}. 
Such measurements at low energies have confirmed the qualitative features of the theory, though uncertainties remain in the transition region where higher-order quantum electrodynamical (QED) and nuclear effects become significant~\cite{Milstein:1994zz, Schumacher:1999zz,Sommerfeldt:2023acc}. 
No DS measurement has yet been performed in the multi-GeV regime accessible at modern particle colliders. Ultraperipheral collisions (UPCs) of protons and heavy ions at colliders generate exceptionally intense electromagnetic (\elm) fields, which can be described in terms of quasireal photon fluxes within the equivalent photon approximation (EPA)~\cite{vonWeizsacker:1934nji,Williams:1934ad}. These photon fluxes enable photon-induced interactions at center-of-mass (\cm) energies far exceeding those accessible in fixed-target experiments~\cite{Bertulani:2005ru,Baltz:2007kq}. 
Future facilities, such as the BNL Electron-Ion Collider (EIC) with its planned electron-gold (e-Au) collision program~\cite{AbdulKhalek:2021gbh}, can further extend these studies to new collision systems. The coherently emitted quasireal photon flux from each Pb (Au) ion scales as $Z^2$ and extends up to characteristic virtualities and photon energies\footnote{Natural units $\hbar=c=1$ are used throughout the paper.} of order $Q_{\max}\approx 1/R\approx 30$~MeV and $\Eg_{\max}\approx\gamma_\mathrm{L}/R\approx 90~(3.5)$~GeV, respectively, where $R\approx 7$~fm is the nuclear charge radius and $\gamma_\mathrm{L}\approx 3000~(120)$ the beam Lorentz factor at the LHC~(EIC)~\cite{Shao:2022cly}.
The successful observation at the LHC of the closely related light-by-light (LbL) scattering process~\cite{dEnterria:2013zqi} in PbPb UPCs~\cite{ATLAS:2017fur,CMS:2018erd,ATLAS:2020hii,CMS:2024bnt} demonstrates the unique potential of these collisions to probe Delbrück scattering in a previously unexplored high-energy regime. 

Theoretically, previous studies of the DS process at nuclear colliders~\cite{Ginzburg:2007dr,Ginzburg:2008zza} were restricted to estimates of the cross section for Pb-Pb and e-Au under simplifying assumptions (in particular, point-like nuclei), for photon energies in the sub-GeV regime, $m_\mathrm{e} \ll \Eg \ll \gamma_\mathrm{L} m_\mathrm{e}$, where $m_\mathrm{e}$ denotes the electron mass. In this work, we calculate the total DS production cross sections ---as well as differential cross sections in the photon total ($\Eg$) and transverse ($\ETg$) energies, and pseudorapidity ($\etag$)---in UPCs at the LHC (including p-Pb collisions, for the first time) and EIC. Our analysis incorporates all-order Coulomb corrections (Fig.~\ref{Fig:Feynman}, right)~\cite{Cheng:1969eh,cheng:1969,Sommerfeldt:2023acc,Sommerfeldt:2023yhk}, all relevant virtual contributions to the loop box, as well as realistic form factors, photon fluxes, and survival probabilities for the colliding hadrons, obtained from analytical calculations complemented with the \gammaUPC~code~\cite{Shao:2022cly}. We present the predicted yields at the LHC, including the LHCb~\cite{LHCb:2008vvz} and ALICE FoCal~\cite{ALICE:2024jtt} calorimeters and the ALICE/ATLAS/CMS zero-degree calorimeters (ZDCs)~\cite{Grachov:2006ke,Oppedisano:2009zz,White:2010zzd}, as well as within the corresponding acceptances of the ePIC experiment at the EIC, and demonstrate that the process can yield a substantial number of observable events and thereby provide novel opportunities to probe QED in the high-energy regime.
\vspace{0.15cm}

\hspace{-0.35cm}\textit{Theoretical framework---}
To describe single-photon production via DS in ultrarelativistic collisions of two particles with charge numbers $Z_1$ and $Z_2$, it is convenient to work in the rest frame of the target nucleus $Z_1$ (Fig.~\ref{Fig:Feynman}). In this frame, DS can be viewed as the scattering of high-energy photons, associated with the \elm\ field of the projectile $Z_2$, moving with Lorentz factor $\gamma'_\mathrm{L}=2\gamma_\mathrm{L}^2-1$, off the Coulomb field of the target nucleus (primed quantities hereafter are evaluated in the target rest frame). In the high-energy limit, the DS cross section is strongly forward-peaked, and the Delbrück amplitude for a point-like nucleus is known to all orders in $\alpha Z_1$, where $\alpha$ is the fine structure constant~\cite{Cheng:1969eh,cheng:1969}. Generalizing this formalism to an arbitrary nuclear charge form factor, the amplitude for elastic scattering of a photon of energy $\omega$ and momentum transfer $\boldsymbol{\Delta} = \boldsymbol{q}_\mathrm{f} - \boldsymbol{q}_\mathrm{i}$ (where $\boldsymbol{q}_\mathrm{i,f}$ are the momenta of the incoming and outgoing photons), can be factorized as
\begin{equation}
\label{Eq:MD}
M_\mathrm{i,f} =
2i\omega (\alpha Z_1)^2
\!\!\!\int\!\!\textrm{d}^2\boldsymbol{q}_\perp\,
P_1(\boldsymbol{q}_\perp,\boldsymbol{\Delta})
P_2(\boldsymbol{q}_\perp,\boldsymbol{\Delta})
g_\mathrm{i,f}^\gamma(\boldsymbol{q}_\perp,\boldsymbol{\Delta}),
\end{equation}
where 
$g_\mathrm{i,f}^\gamma$ is the photon impact factor, and $P_{1,2}$ are nuclear impact factors
defined as
\begin{equation}
\label{Eq:P12}
\begin{aligned}
P_{1,2}(\boldsymbol{q}_\perp,\boldsymbol{\Delta})
= &\frac{1}{4\pi\alpha Z_1}
\int \textrm{d}^2\boldsymbol{b}\,
e^{i\boldsymbol{Q}_{1,2}\cdot\boldsymbol{b}}
\\
\times &
\left[
1-\exp\left(
\mp 2i\alpha Z_1
\int \textrm{d}^2\boldsymbol{q}'_\perp\,
e^{-i\boldsymbol{q}'_\perp\cdot\boldsymbol{b}}
\frac{f(\boldsymbol{q}_\perp'^2)}
{\boldsymbol{q}_\perp'^2+\lambda^2}
\right)
\right]~,
\end{aligned}
\end{equation}
where $\boldsymbol{b}$ is the transverse impact-parameter coordinate, $\boldsymbol{q}'_\perp$ is the transverse momentum transferred by the Coulomb field, $\boldsymbol{Q}_{1,2}=\boldsymbol{\Delta}/2\pm\boldsymbol{q}_\perp$, and $f(\boldsymbol{q}_\perp'^2)$ is the nuclear electric charge form factor, normalized to unity at zero momentum transfer. The parameter $\lambda$ is an infrared regulator, introduced as a fictitious photon mass, which can be eliminated when taking the $\lambda \to 0$ limit in the product $P_1 P_2$. 
The final expression can be evaluated numerically (see Suppl.\ Material~\ref{sec:App}).
The amplitude~\eqref{Eq:MD} is equivalent to the sum of all diagrams $M^1_{2n'}$ of Fig.~\ref{Fig:Feynman} (right). For equal colliding charges, exchanging the role of the target and projectile nucleus gives all diagrams of order $M^{2n}_1$, whereas the remaining higher-order contributions are suppressed by the Weizsäcker-Williams logarithm~\cite{Ginzburg:2007dr}.

In the EPA, the differential cross section to produce DS photons in the UPC of projectile and target nuclei, in the target rest frame, is given by
\begin{equation}
    \frac{\textrm{d}^2\sigma}{\textrm{d}\omega_\mathrm{f}'\textrm{d}\Omega'} = \int \frac{\textrm{d}\omega_\mathrm{i}'}{\omega_\mathrm{i}'} \textrm{d}Q^2~\frac{\textrm{d}^2N}{\textrm{d}\omega_\mathrm{i}'\textrm{d}Q^2} \frac{\textrm{d}^2\sigma^\text{DS}}{\textrm{d}\omega_\mathrm{i}'\textrm{d}\Omega''} \delta(\omega_\mathrm{i}'-\omega_\mathrm{f}')~,
\end{equation}
where $\sigma^\text{DS}$ is the Delbrück cross section obtained from the amplitude~\eqref{Eq:MD} in the rotated frame defined by the propagation direction of the emitted equivalent photon and d$N$ is the EPA photon spectrum 
with virtuality $Q^2 = ({\boldsymbol{k_\perp'}}^2 + \omega_\mathrm{i}'^2/\gamma_\mathrm{L}'^{2})/(1-\omega_\mathrm{i}'/\gamma'_\mathrm{L})$. The flux of EPA photons from the projectile nucleus is
\begin{equation}
    \frac{\mathrm{d}^2N}{\textrm{d}\omega_\mathrm{i}'\textrm{d}Q^2} = \frac{\alpha Z_2^2}{\pi} \left(1-\frac{Q^2_{\rm min}}{Q^2}\right) f^2(Q^2) \frac{1}{Q^2}~.
\end{equation}
For the lead, gold, and proton photon fluxes, as well as the associated survival probabilities, we use their Woods--Saxon charged form factors as parametrized in the \gammaUPC\ code, which are known to accurately reproduce the photon-fusion dilepton measurements at the LHC~\cite{Shao:2024dmk,CMS:2024bnt}. For e-Au, the electron $\gamma$ flux is modeled using the parametrization of Ref.~\cite{Frixione:1993yw} with default $Q^2_{\max} = 1$~GeV$^2$ (results for alternative $Q^2_{\max}$ values are also shown), and no ion survival factor is applied.

The virtual contributions from the box diagrams entering the DS amplitude (Fig.~\ref{Fig:Feynman}) include the charged leptons at leading order in QED~\cite{Euler:1935zz,Heisenberg:1936nmg,Karplus:1950zz}. Higher-order QED corrections to the box are known to modify the LbL cross sections in UPCs at the LHC by up to 5\%~\cite{Bern:2001dg,Bardin:2009gq,AH:2023kor,AH:2023ewe,Bondarenko:2024qee,AbdulHameed:2026utd}. Hadronic contributions to the LbL box are poorly known, but are expected to be subleading to the leptonic loops in particular for the low-$\ETg$ DS photons, and are not included in our calculations.
\vspace{0.15cm}

\begin{figure}[hpb!]
\centering
\includegraphics[width=0.95\linewidth]{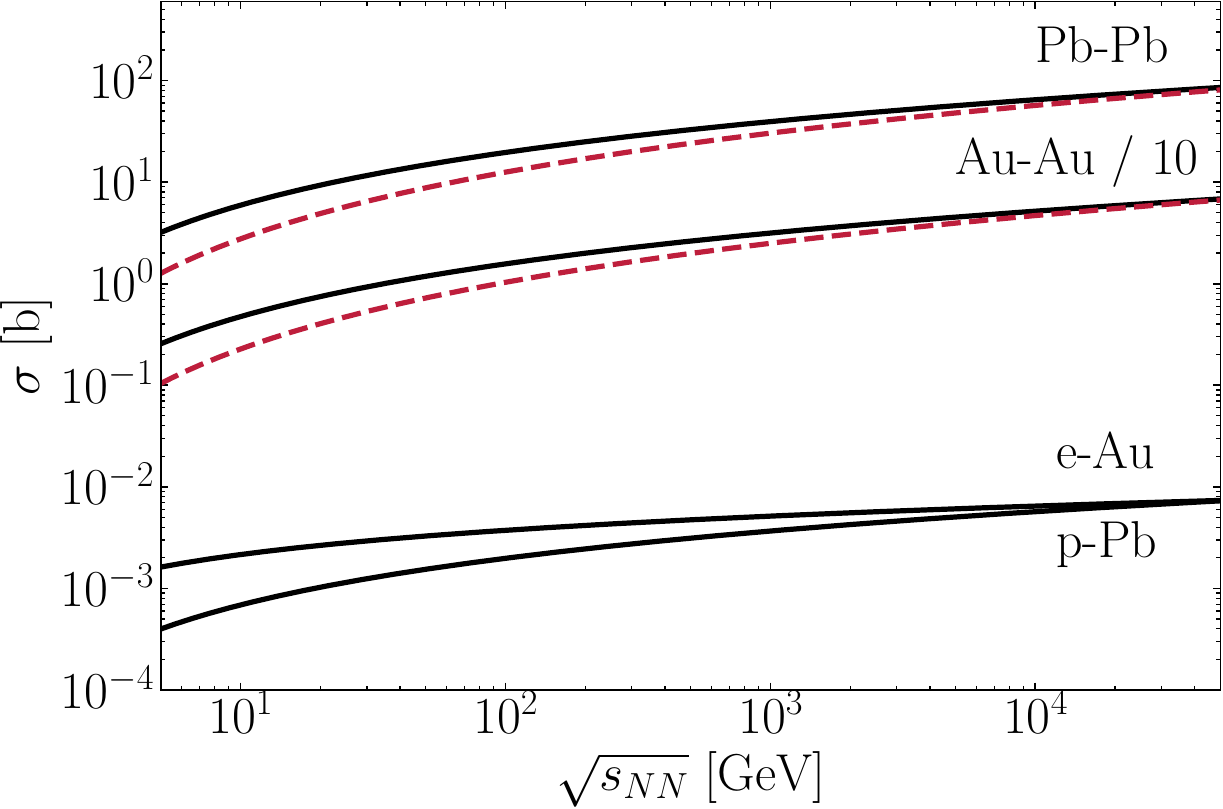}
\caption{Total DS cross sections in Pb-Pb, Au-Au (scaled down by a factor of 10 for visual clarity), p-Pb, and e-Au as a function of $\sqrtsNN$. The red dashed curve shows the simplified point-like prediction for Pb-Pb and Au-Au~\cite{Ginzburg:2007dr,Ginzburg:2008zza}.
\label{fig:sigmaDS_vs_sqrts}}
\end{figure}

\hspace{-0.35cm}\textit{Results---}
Figure~\ref{fig:sigmaDS_vs_sqrts} shows the total DS cross section as a function of \cm\ energy in Pb-Pb, Au-Au, p-Pb, and e-Au collisions. The cross sections scale with collision energy as $\ln^2(\gamma_\text{L,1}\gamma_\text{L,2})$. The dashed red curves show the point-like result for Pb-Pb and Au-Au~\cite{Ginzburg:2007dr,Ginzburg:2008zza}, which lies below our prediction owing to the 
inclusion of all charged-lepton loops, and the use of realistic nuclear form factors. The impact of the latter is more pronounced at lower $\sqrtsNN$, while the two predictions approach each other asymptotically at large \cm\ energies. The total DS cross section in Pb-Pb is eight times larger than the total hadronic cross section, $\sigma_\text{PbPb}=7.7$~b~\cite{Loizides:2017ack}, though the produced DS photons are very soft and emitted forward. The p-Pb and e-Au cross sections are suppressed relative to Pb-Pb by the approximate $Z^2$ scaling. At lower $\sqrtsNN$, however, the e-Au cross sections exceed those in p-Pb because the electron EPA photon spectrum is harder, with a substantial contribution from photons carrying a large fraction of the $\mathrm{e}^\pm$ beam energy.

\begin{table}[htpb!]
\begin{ruledtabular}
\caption{Predicted total, fiducial, and ZDC production cross sections for DS monophotons, and corresponding expected fiducial and ZDC yields, in UPCs at the LHC and EIC. The fiducial selections correspond to $\ETg > 0.2$\,GeV within LHCb ($2<\etag<5$, upper row entries) and FoCal ($3.2 < \etag < 5.8$, lower row entries) for Pb-Pb and p-Pb, 
and within ePIC ($|\etag|<3.5$) for e-Au. The ZDC selection requires $|\etag|\gtrsim 8.3$~and $\Eg\gtrsim 100$\,GeV at the LHC, and  $|\etag|\gtrsim 6$ and $\Eg\gtrsim 0.2$\,GeV~at~EIC.
\label{tab:sigma_DS}}
\resizebox{\columnwidth}{!}{%
\begin{tabular}{lccccc}
System, $\sqrtsNN$, $\LumiInt$
& $\sigma_\text{tot}$
& $\sigma_\text{fid}$
& $N_\text{fid}$
& $\sigma_\textsc{zdc}$
& $N_\textsc{zdc}$ \\ \hline
\noalign{\vskip 3pt}
Pb-Pb, 5.52 TeV, 10 nb$^{-1}$
& 61 b
& \makecell{2.7\,$\mu$b \\ 0.8\,$\mu$b}
& \makecell{27$\cdot10^3$ \\ 8$\cdot10^3$}
& 8.3\,mb
& 83$\cdot10^6$ \\
\noalign{\vskip 3pt}
p-Pb, 8.8 TeV, 10 pb$^{-1}$
& 5.9\,mb
& \makecell{2.3\,$\mu$b \\ 0.7\,$\mu$b}
& \makecell{23$\cdot10^6$ \\ 7$\cdot10^6$}
& 29\,$\mu$b
& 29$\cdot10^7$ \\
e-Au, 28.6 GeV, 1 fb$^{-1}$
& 2.9\,mb
& 24\,$\mu$b
& 2.4$\cdot 10^{9}$
& 0.1\,mb
& $10^{11}$ \\

e-Au, 89.0 GeV, 1 fb$^{-1}$
& 3.8\,mb
& 29\,$\mu$b
& 2.9$\cdot 10^{9}$
& 0.3\,mb
& 3$\cdot 10^{11}$
\end{tabular}
}
\end{ruledtabular}
\end{table}

We now turn to the prospects for observing the DS process at current and future colliders. The experimental signature is an otherwise empty event containing a single low-$\ETg$ forward photon. At the LHC, the ZDC \elm\ calorimeter sections can reconstruct photons at very forward rapidities, $|\etag|\gtrsim 8.3$, for $E_\gamma\gtrsim 100$~GeV. At more central acceptances, the LHCb and ALICE calorimeters can reconstruct 
photons over $2<\etag<5$ (LHCb) and $3.2 < \etag < 5.8$ (FoCal) for $E_T^\gamma\gtrsim 0.2$~GeV. At the EIC, the central (ZDC) ePIC detector covers $|\etag|<3.5~(6.0)$ with comparable $E_T^\gamma\approx 0.2$~GeV thresholds. Table~\ref{tab:sigma_DS} summarizes the predicted total, fiducial (LHCb, FoCal, ePIC), and ZDCs cross sections for Delbrück scattering, along with their corresponding expected event yields at the LHC and EIC. The yields are obtained by multiplying the corresponding cross sections by the integrated luminosities ($\LumiInt$) listed. For p-Pb, we take $\LumiInt = 10$~pb$^{-1}$~\cite{dEnterria:2025jgm}, while for the EIC, we consider the lowest and highest \cm\ energies achievable at the collider 
and a $\LumiInt = 1$~fb$^{-1}$ reference value.

\begin{figure}[htpb!]
\centering
\includegraphics[width=0.92\linewidth]{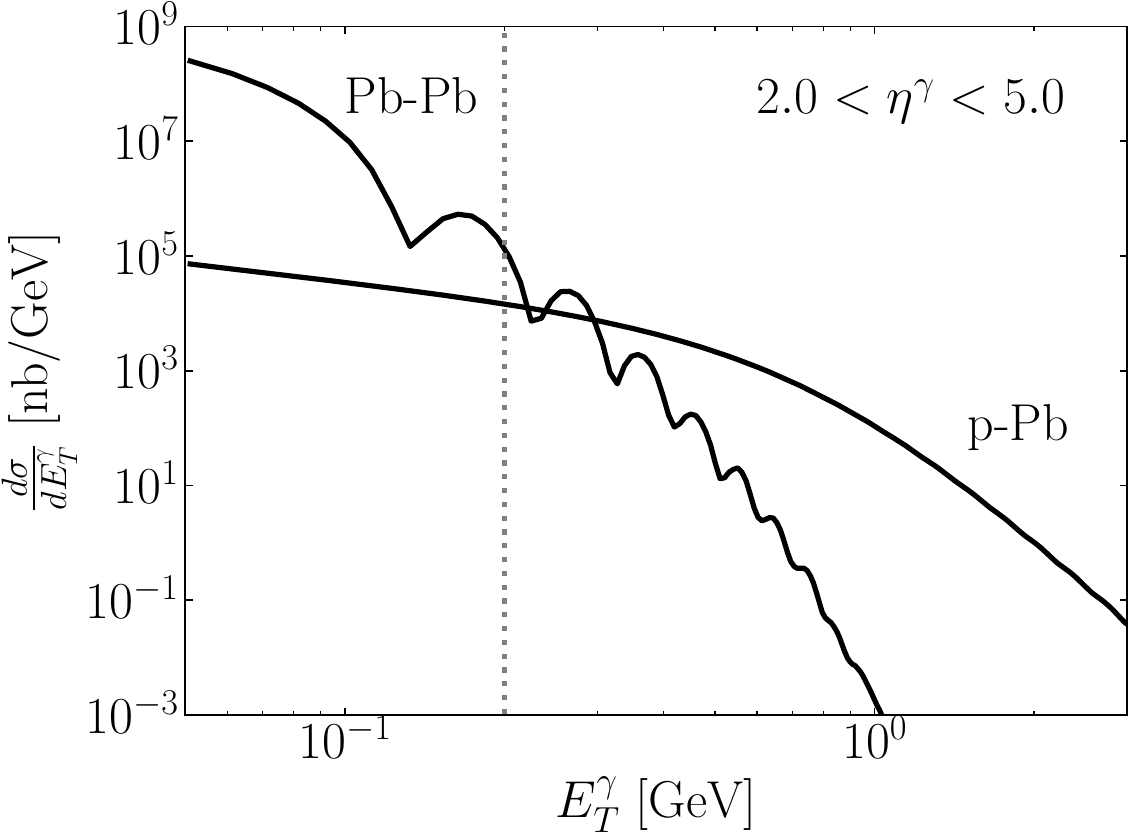}
\includegraphics[width=0.9\columnwidth]{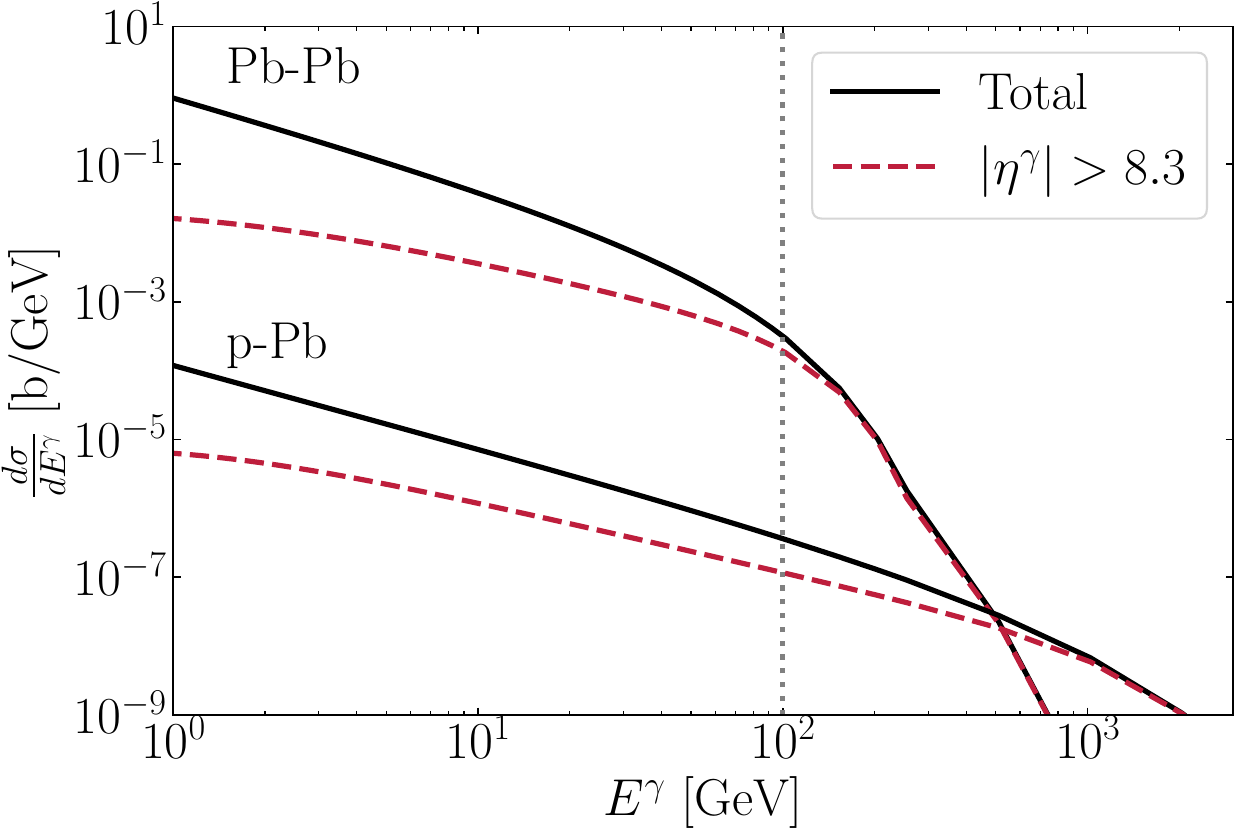}
\caption{Differential DS cross sections in Pb-Pb and p-Pb at the LHC 
as a function of $\ETg$ (top; within the LHCb acceptance $2.0 < \etag < 5.0$), and as a function of $\Eg$ (bottom; with the dashed curve indicating the ZDC acceptance). Vertical dotted lines indicate approximate experimental $\ETg$ and $\Eg$ thresholds. \label{fig:dsigmaDS_LHC}}
\end{figure}

Figure~\ref{fig:dsigmaDS_LHC} shows the predicted DS differential cross sections in Pb-Pb and p-Pb at the LHC as a function of $\ETg$ within the LHCb acceptance (top) and as a function of $\Eg$ (bottom; the dashed curves corresponding to the ZDC coverage).
The $\ETg$ spectrum in Pb-Pb is enhanced by a factor of about $Z^2$ compared to that in p-Pb collisions, but is significantly softer. This difference reflects the harder EPA photon spectrum of the proton, which extends to virtualities of order $Q\approx 0.3$~GeV, roughly ten times larger than the Pb one. For the Pb-Pb integrated luminosities considered here, one expects to observe $\mathcal{O}(10^{4})$ DS photons over $\ETg\approx 0.2$--0.7~GeV in the LHCb and FoCal acceptances (see also Fig.~\ref{fig:dsigmaDS_Focal}).
The Pb-Pb spectrum also exhibits diffractive-like structures arising from the Pb form factor, though these features may be smeared out by the finite energy resolution of the \elm\ calorimeters. The DS spectrum in p-Pb collisions extends to substantially higher $E_T^\gamma\approx 3$~GeV values than in Pb-Pb, yielding $\mathcal{O}(10^{7})$ events produced within the LHCb and FoCal detectors. The harder DS spectrum makes p-Pb UPCs a particularly promising channel for an experimental DS measurement at the LHC. The ZDCs are also expected to record $\mathcal{O}(10^{8})$ DS events in Pb-Pb and p-Pb UPCs over $\Eg\approx 0.1$--1~TeV. To date, ZDC studies have focused primarily on neutron detection at TeV energies. The measurement of DS photons would therefore require a dedicated assessment of the performance and photon-reconstruction capabilities of the ZDC \elm\ sections.

\begin{figure}
\centering
\includegraphics[width=0.92\linewidth]{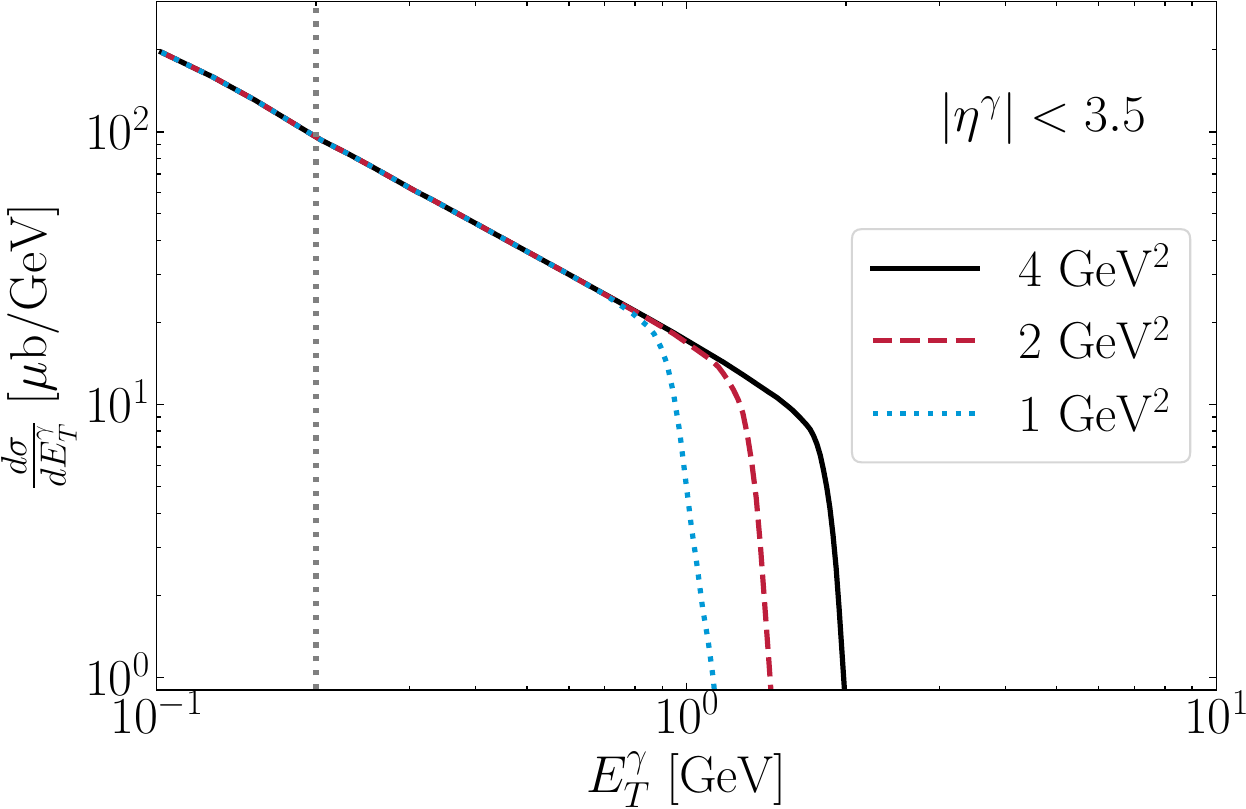}
\includegraphics[width=0.9\linewidth]{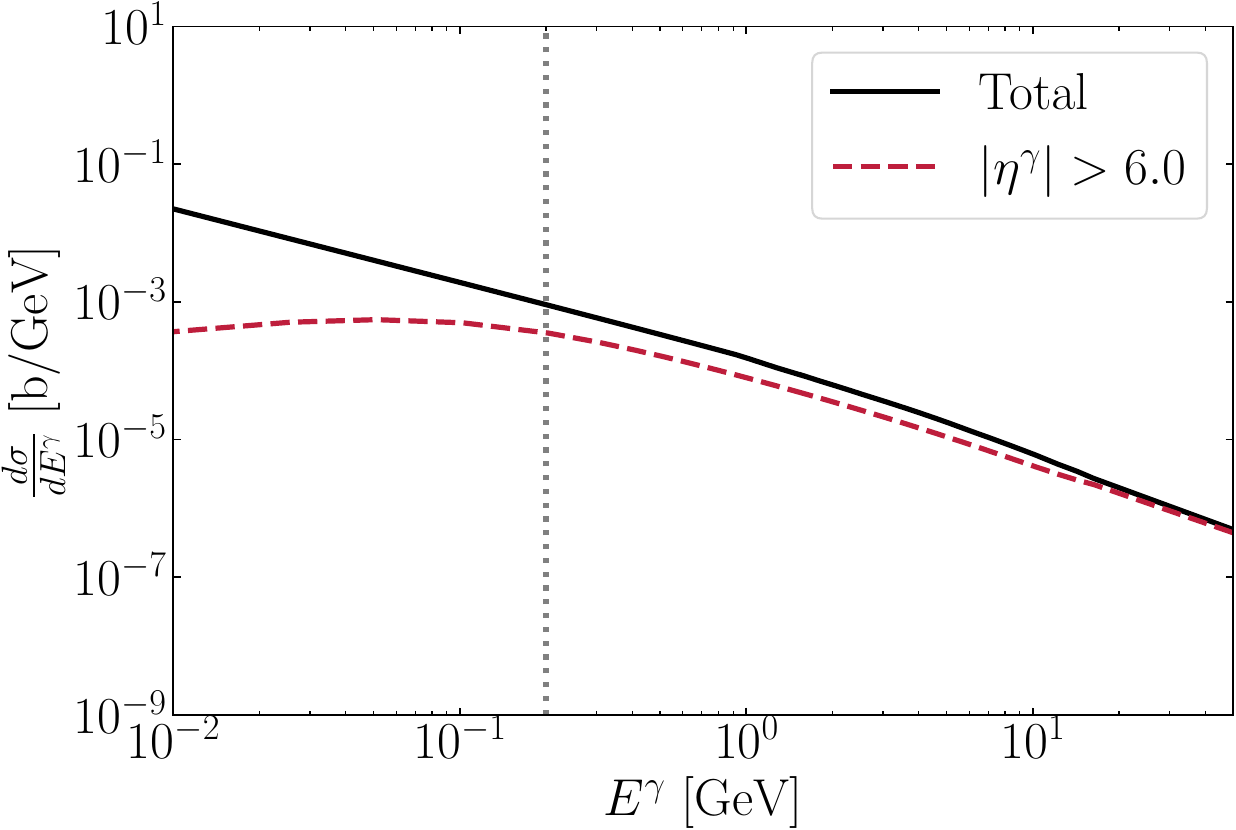}
\caption{
Differential DS cross sections in e-Au at $\sqrtsNN = 89$~GeV as a function of $\ETg$ (top; within $|\etag| < 3.5$ for three maximum $\gamma$ virtualities, $Q^2_{\max}=1,2,4$~GeV$^2$), and of $\Eg$ (bottom; the dashed curve indicating the ZDC acceptance). Vertical dotted lines indicate experimental 0.2~GeV energy thresholds. 
\label{fig:dsigmaDS_EIC}
}
\end{figure}

Figure~\ref{fig:dsigmaDS_EIC} shows differential cross sections in e-Au at $\sqrtsNN = 89$~GeV as functions of $\ETg$ within the ePIC acceptance (top) and of $\Eg$ (bottom, with the dashed curves corresponding to the ZDC coverage). The different $\ETg$ distributions reflect three choices for the maximum virtuality allowed to the photons emitted by the electron beam, $Q_{\max}^2=1, 2, 4$~GeV$^2$. Although the $Q_{\max}^2$ choice is somewhat conventional, larger values increase the contribution from configurations in which the scattered electron also falls within the central ePIC acceptance. Enormous samples of $\mathcal{O}(10^{9})$ and $\mathcal{O}(10^{11})$ DS events are expected in the central calorimeters, over $\ETg\approx 0.2$--3~GeV, and the ZDCs, over $\Eg\approx 0.2$--50~GeV, respectively, opening a new window onto precision studies of strong-field QED under unprecedented conditions.

While the number of produced DS events is very large for most of the considered experimental configurations, signal losses are expected when including trigger and reconstruction efficiencies. In addition, for an actual measurement, instrumental and physics backgrounds need to be evaluated. Whereas instrumental and reconstruction effects need detailed detector simulations that go beyond the scope of this work, we can at least indicate the potential irreducible background processes. At forward rapidities, single-photon production at heavy-ion colliders receives contributions from various sources, including coherent nuclear bremsstrahlung emitted by the electromagnetically deflected Pb ions~\cite{Ginzburg:2007dr}, as well as photons from the decay of giant dipole resonances (GDRs) excited during mutual electromagnetic dissociation~\cite{Baur:2003gv} of the ion(s). 
Coherent bremsstrahlung produces photons that are strongly peaked in the forward direction, and its overall cross section is smaller than that of DS by a factor of $\sigma_\text{brems}/\sigma_\text{DS}\approx 20\,m_\mathrm{e}^2/(\alpha^2 m_\mathrm{A})^2\approx 1/20$ (where $m_\mathrm{A}$ is the nucleus mass)~\cite{Ginzburg:2007dr}.
Owing to the large Lorentz boost of the emitting nucleus, GDR deexcitation produces forward photons and neutrons with energies in the TeV range, well above the few-hundred-GeV energy range characteristic of DS photons. The GDR background can therefore be suppressed through suitable $\Eg$ criteria. Diffractive photon scattering (aka.\ real Compton scattering, RCS), in which an incoming EPA $\gamma$ scatters from the nuclear partonic structure~\cite{Goncalves:2017uhf,Bulhoes:2026mgp}, is another potential background to DS. This process has a total cross section a few orders of magnitude smaller than that of DS (and existing calculations ignore the ion survival), and produces monophotons at more central rapidities and higher $\ETg$. Separation of RCS and DS photons can be achieved with combined $(\ETg,\etag)$ template fits. The p-Pb measurement is expected to have even smaller backgrounds than Pb-Pb, since 
the other monophoton production processes are comparatively suppressed, while $10^{7}$--$10^{9}$ DS signal events are expected. In e-Au collisions, coherent bremsstrahlung is suppressed, as in Pb-Pb, by a factor of ${\sim}15$ compared to DS~\cite{Ginzburg:2008zza}, but deeply virtual Compton scattering (DVCS) also produces monophoton final states. In DVCS, a photon emitted by the electron scatters elastically from the partonic structure of the ion (coherent) or nucleon (incoherent)~\cite{Aschenauer:2013hhw}. At EIC energies, the coherent DVCS cross section can be comparable to that of DS, but its contribution is concentrated at much smaller $\ETg$ because the requirement that the Au ion remain intact restricts the momentum transfer to very small $|t|$. Incoherent DVCS extends to larger $\ETg$, but its cross section is smaller by up to two orders of magnitude~\cite{Cepila:2026uyd}.

\hspace{-0.35cm}\textit{Summary---} We have investigated Delbrück scattering (DS) in ultraperipheral collisions (UPCs) as a novel source of high-rate monophoton events at heavy-ion colliders. In this process, closely related to light-by-light scattering, three photons fuse ($\gagaga\to\gamma$) as a quasi-real photon emitted by one beam scatters off the intense Coulomb field of the opposing heavy ion. The absence of hadronic interactions and the exceptionally strong nuclear-charge enhancement of the cross section ---scaling as $Z^6$ in nucleus-nucleus (A-A) and $Z^4$ in proton- and electron-nucleus (p-A and e-A) UPCs--- make DS monophoton production a striking manifestation of nonlinear QED at high energies. Within a theoretical framework incorporating all-order Coulomb corrections, the relevant loop contributions, and realistic photon fluxes and ion-survival probabilities, we obtain total DS cross sections of $\sigma^\text{DS}=61$~b and 5.9~mb in Pb-Pb and p-Pb at nucleon-nucleon center-of-mass energies of $\sqrtsNN=5.5$ and 8.8~TeV, respectively, and $\sigma^\text{DS}=3.8$~mb in e-Au at the top EIC energy of $\sqrtsNN=89$~GeV. Differential cross sections as functions of $\Eg$, $\ETg$, and $\etag$ are presented for all collision systems. The DS photons are predominantly produced at very forward rapidities, making the process experimentally accessible with zero-degree calorimeters (ZDCs), as well as the LHCb, ALICE (FoCal), and EIC calorimeters. For the integrated luminosities considered, the predicted fiducial yields range from $10^{7}$ to $10^{11}$ in the ZDCs and $10^{4}$ to $10^{9}$ in the more central calorimeters. The largest fiducial event samples are expected in p-Pb and e-Au collisions thanks to the harder photon spectra from the proton and electron beams. Although trigger and reconstruction inefficiencies may reduce these yields, the expected DS samples remain substantial, and the signal can be distinguished from competing single-$\gamma$ physics backgrounds. The observation of DS would provide new insights into photon scattering in the high-energy regime and constitute the first observation of a three-photon fusion process at a collider, establishing UPCs as a powerful laboratory for probing strong-field QED.
\vspace{0.1cm}

\textit{Acknowledgments---}
We thank Hua-Sheng~Shao and Luca Maxia for informative discussions. Support from the European Union's ``Horizon Europe'' research and innovation programme under the HADRON-2030 Grant Agreement No.\ 101292522 is acknowledged.\\



\bibliographystyle{myutphys}
\bibliography{references}

\clearpage


\section{Supplemental Material}

\subsection{Delbrück scattering amplitude}
\label{sec:App}
Here, we briefly summarize the expressions used to compute the Delbrück amplitude in the high-energy, small-angle approximation for arbitrary nuclear form factors. For a point-like nucleus, $f(\boldsymbol{q}_\perp')=1$, the integrals defining $P_{1,2}$ in Eq.~(\ref{Eq:P12}) can be evaluated analytically, allowing the fictitious photon mass $\lambda$ to be eliminated after integration. For a realistic nuclear form factor, however, the integrals cannot be performed analytically. One must therefore first isolate the infrared (IR) divergences, which cancel between $P_1$ and $P_2$, before obtaining expressions suitable for numerical evaluation. First, we introduce polar coordinates for the integral over $\boldsymbol{b}$ and $\boldsymbol{q}_\perp'$ and solve the integrals over the angles analytically:
\begin{widetext}
\begin{equation}
    P_{1,2}(\boldsymbol{q}_\perp, \Delta) = (4\pi\alpha Z)^{-1} 2\pi\int_0^\infty \mathrm{d}b~b~J_0(Q_{1,2}b) \left[1 - \exp\left(\mp 2i\alpha Z\int_0^\infty \textrm{d}q_\perp'~q_\perp'~\frac{J_0(q_\perp'b)f(q_\perp'^2)}{q_\perp'^2+\lambda^2}\right)\right]~,
\end{equation}
where we have used the integral representation of the $J_0$ Bessel function. We can now explicitly extract the IR divergent part from the integral in the exponent. One can show that
\begin{equation}
    \begin{aligned}
        \int_0^\infty \textrm{d}q_\perp'~q_\perp'~\frac{J_0(q_\perp'b)f(q_\perp'^2)}{q_\perp'^2+\lambda^2} &= -\log (\lambda) + b\int_0^\infty \textrm{d}q_\perp'\log (q_\perp')J_1(q_\perp'b)f(q_\perp'^2) - \int_0^\infty \textrm{d}q_\perp'\log (q_\perp')J_0(q_\perp'b)f'(q_\perp'^2)\\
        &\equiv-\log (\lambda)+I(b)~.
    \end{aligned}
\end{equation}
From integration by parts, we get
\begin{equation}
    P_{1,2}(\boldsymbol{q}_\perp, \Delta) = \pm i \lambda^{\pm 2i\alpha Z} \int_0^\infty \mathrm{d}b~b~\frac{J_1(Q_{1,2}b)}{Q_{1,2}} \left[ \int_0^\infty \textrm{d}q_\perp'~J_1(q_\perp'b)f(q_\perp'^2)\right]\exp\left(\mp 2i\alpha Z~I(b)\right)~,
\end{equation}
and so we obtain the final expression for the product of $P_1$ and $P_2$:
\begin{equation} \label{Eq:P12Final}
    \begin{aligned}
        P_1(\boldsymbol{q}_\perp, \boldsymbol{\Delta})P_2(\boldsymbol{q}_\perp, \boldsymbol{\Delta}) = \int_0^\infty \mathrm{d}b_1~b_1~\int_0^\infty \mathrm{d}b_2~b_2~\frac{J_1(Q_{1}b_1)}{Q_{1}} &\frac{J_1(Q_{2}b_2)}{Q_{2}} \left[ \int_0^\infty \textrm{d}q_\perp'~J_1(q_\perp'b_1)f(q_\perp'^2)\right]\\
        &\times \left[ \int_0^\infty \textrm{d}q_\perp'~J_1(q_\perp'b_2)f(q_\perp'^2)\right]\exp\left(2i\alpha Z[I(b_2)-I(b_1)]\right)~,
    \end{aligned}
\end{equation}
which is finite and can be evaluated numerically.
\end{widetext}

For the case of $f(q_\perp^2)=1$, it is easy to analytically solve the integrals over $q_\perp'$, and we obtain
\begin{equation}
\begin{aligned}
        P_1(\boldsymbol{q}_\perp, \boldsymbol{\Delta})P_2(\boldsymbol{q}_\perp, \boldsymbol{\Delta}) =& \int_0^\infty \mathrm{d}b_1~\int_0^\infty \mathrm{d}b_2~\\
        &\times\frac{J_1(Q_{1}b_1)}{Q_{1}} \frac{J_1(Q_{2}b_2)}{Q_{2}} b_1^{2i\alpha Z}b_2^{-2i\alpha Z} \\
        &= Q_1^{-2-2i\alpha Z} Q_2^{-2+2i\alpha Z}~,
\end{aligned}
\end{equation}
which is the classical expression by Cheng and Wu~\cite{cheng:1969,Cheng:1969eh}. Next, using $\int_0^\infty \mathrm{d}x~xJ_1(ax)J_1(bx) = \delta(a-b)/a$, we can express the lowest-order contribution as
\begin{equation}
    P_1(\boldsymbol{q}_\perp, \boldsymbol{\Delta})P_2(\boldsymbol{q}_\perp, \boldsymbol{\Delta}) = Q_1^{-2}Q_2^{-2} f(Q_1^2)f(Q_2^2)~,
\end{equation}
which is equivalent to the lowest-order results for a point charge times the nuclear form factor evaluated at the momentum transfer of the two interactions, as expected. 

Although Eqs.~\eqref{Eq:MD} and \eqref{Eq:P12Final} formally provide a basis for numerical evaluation of the Delbrück amplitude, their direct numerical implementation is practically unfeasible due to the rapid oscillations and slow convergence of the corresponding integrands. A more numerically tractable representation can, however, be obtained by performing a Wick rotation. Following the method of Ref.~\cite{Yerokhin:2010}, we decompose the Bessel functions and nuclear form factors into contributions that decay exponentially in the upper and lower complex half-planes. The integration contour is then rotated along the appropriate portions of the imaginary axis, yielding an integral that can be evaluated numerically with good convergence.

\subsection{Additional DS differential cross sections}

\begin{figure}[htpb!]
\centering
\includegraphics[width=0.9\linewidth]{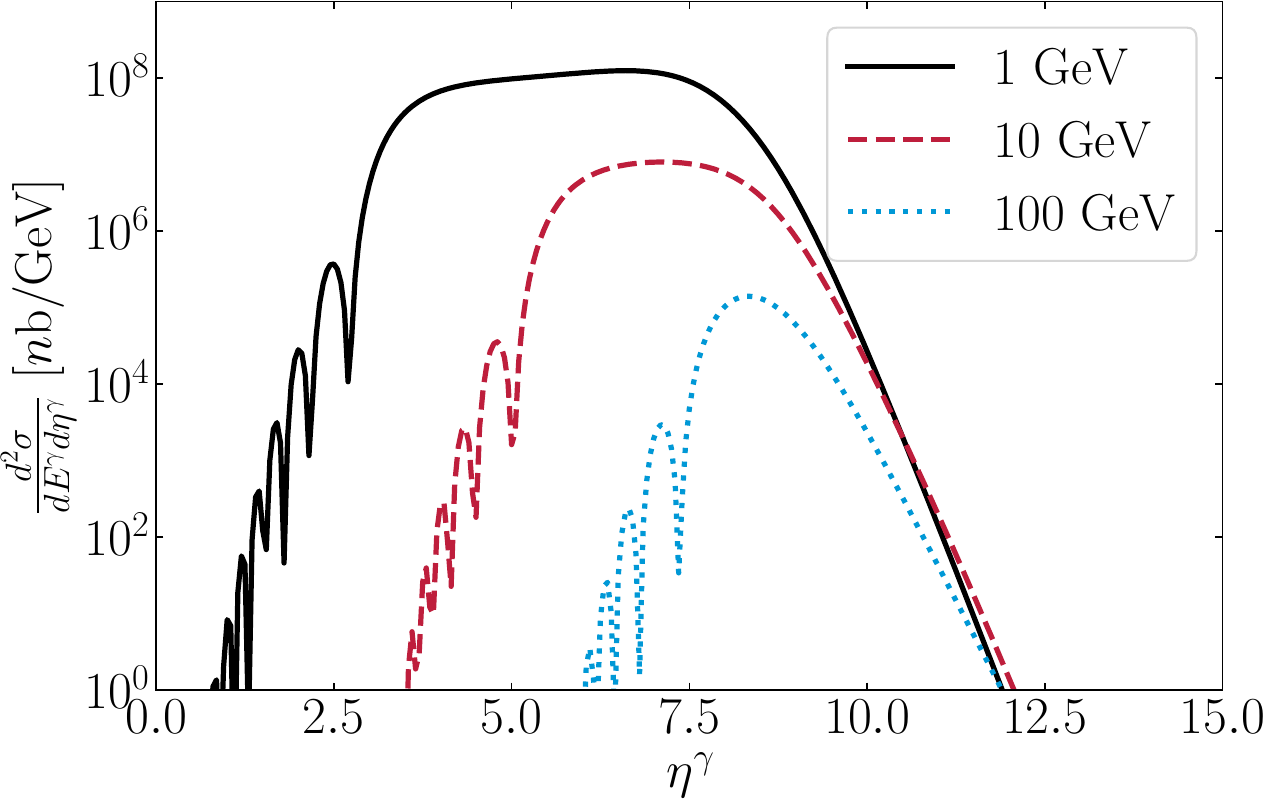}
\includegraphics[width=0.9\linewidth]{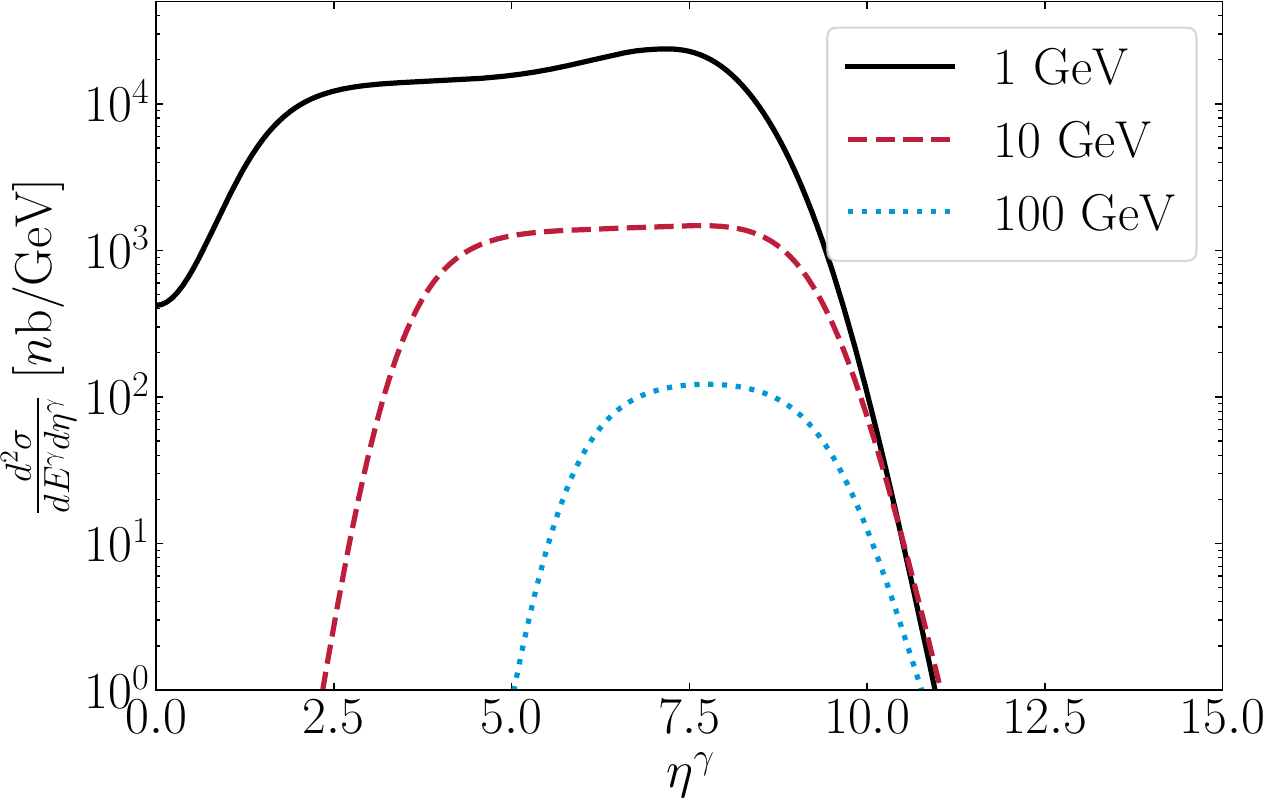}
\caption{Differential DS cross section as a function of rapidity for fixed  monophoton energy values ($\Eg =1,5,100$~GeV) in Pb-Pb (top) and p-Pb (bottom) UPCs at $\sqrtsNN=5.5, 8.8$~TeV, respectively
\label{fig:dsigmaDS_deta_LHC}
}
\end{figure}

\begin{figure}[htpb!]
\centering
\includegraphics[width=0.95\linewidth]{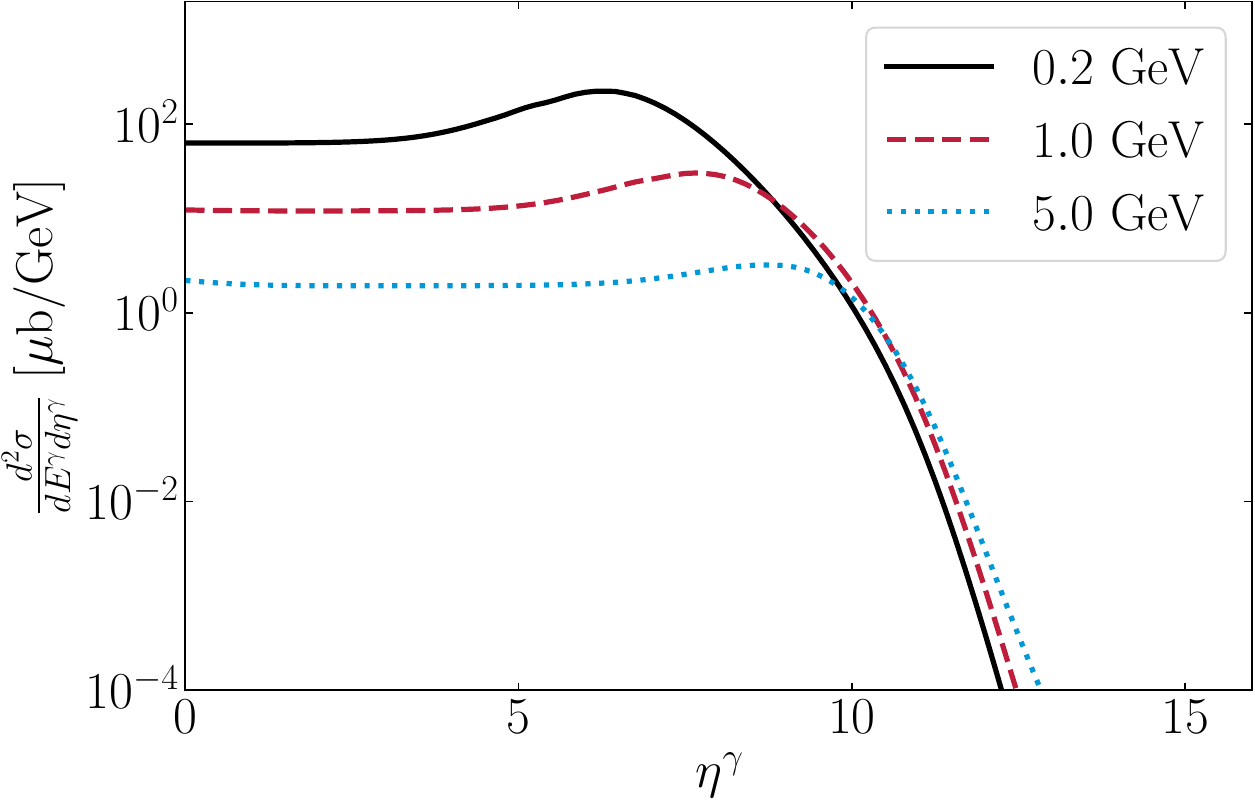}
\caption{Differential DS cross section as a function of rapidity for fixed monophoton energy values ($\Eg = 0.2,~1.0,~5.0$~GeV) in e-Au UPCs at $\sqrts = 89$~GeV. 
\label{fig:dsigmaDS_deta_EIC}
}
\end{figure}

Figure~\ref{fig:dsigmaDS_deta_LHC} shows the rapidity distribution of DS photons produced in Pb-Pb (top) and p-Pb (bottom) UPCs at the LHC for fixed values of the photon energy ($\Eg =1,5,100$)~GeV. The cross sections peak very forward, around the beam rapidity, and decrease for larger photon energies. A qualitatively similar behavior can be seen in the rapidity distributions expected for DS in e-Au UPCs at EIC (Fig.~\ref{fig:dsigmaDS_deta_EIC}).

\begin{figure}[htpb!]
\centering
\includegraphics[width=0.95\linewidth]{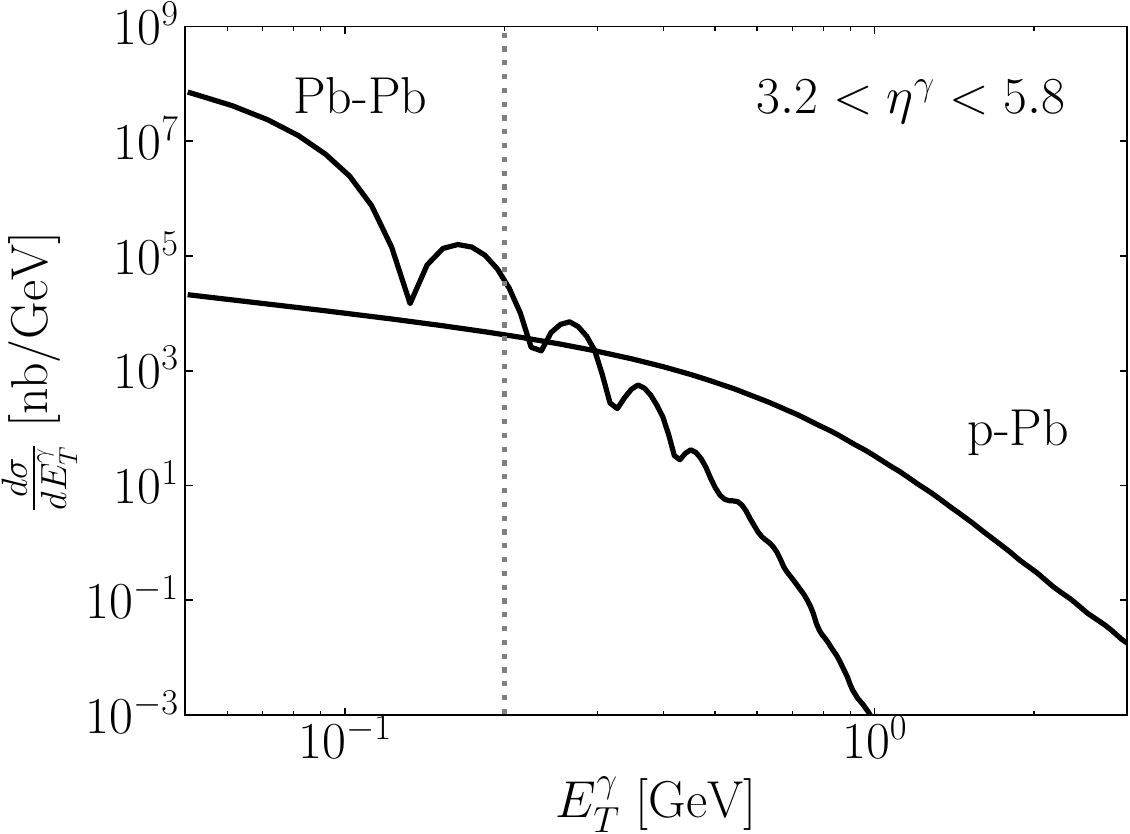}
\caption{Differential DS cross sections in Pb-Pb and p-Pb UPCs at the LHC as a function of $\ETg$ within the ALICE FoCal acceptance ($3.2 < \etag < 5.8$). Vertical dotted lines indicate approximate experimental 0.2~GeV energy thresholds. 
\label{fig:dsigmaDS_Focal}
}
\end{figure}

Figure~\ref{fig:dsigmaDS_Focal} shows the predicted DS differential cross sections in Pb-Pb and p-Pb UPCs at the LHC as a function of $\ETg$ within the ALICE FoCal acceptance.

\end{document}